\pdfoutput=1
\documentclass[aps,pra,reprint,twocolumn,showpacs,showkeys,superscriptaddress,bibliography]{revtex4-2}
\usepackage{amsmath,amssymb,amstext,mathtools}
\usepackage{bm,bbold}
\usepackage{physics}
\usepackage{wasysym,stmaryrd}
\usepackage[english]{babel}
\usepackage{graphicx}
\usepackage{array}[=2016-10-06]
\usepackage{comment}
\usepackage{soul}
\usepackage[dvipsnames]{xcolor}
\usepackage{tikz}
\usepackage{quantikz}
\usepackage[colorlinks,bookmarks=false,citecolor=blue,linkcolor=red,urlcolor=blue]{hyperref}
\definecolor{DY}{rgb}{0.8, 0.6, 0.0} 
\definecolor{DG}{rgb}{0.0, 0.5, 0.0}

\usepackage{mathtools}

\newcommand{\WhateverYouMayDesireE}[1]{
    \begin{tikzpicture}[scale=0.3, baseline=-0.2em, thin, line width=0.25pt]
        \draw[->] (-1, 0) arc[start angle=180, end angle=65, radius=1];
        \filldraw (0, 0)  circle (3.2pt);
       \draw[rotate=0] (0:0.75) \foreach \i in {45,90,...,360} { -- (\i:0.75) } -- cycle;
        \foreach \i in #1 \filldraw (\i*45:0.707) circle (3.2pt);
        \foreach \i in {0,1,2,3,4,5,6,7} \draw (\i*45:0.707) circle (3.2pt);
    \end{tikzpicture}
}

\begin{document}
\title{Engineering genuine multipartite entanglement in Rydberg atom arrays using a mobile atom}
\author{Keshav Venkataraman}
\thanks{These authors contributed equally to this work.}
      \affiliation{Department of Physics, Indian Institute of Science Education and Research, Pune 411 008, Maharashtra, India}  
      \affiliation{Walther-Mei\ss ner-Institut, Bayerische Akademie der Wissenschaften, Garching, Germany}        
      \affiliation{TUM School of Natural Sciences, Technical University of Munich, Garching, Germany}        
      \affiliation{Munich Center for Quantum Science and Technology (MCQST), Munich, Germany}    
\author{Siddharth Seetharaman}
   \thanks{These authors contributed equally to this work.}
         \affiliation{Department of Physics, Indian Institute of Science Education and Research, Pune 411 008, Maharashtra, India}  
\author{Rejish Nath}
      \affiliation{Department of Physics, Indian Institute of Science Education and Research, Pune 411 008, Maharashtra, India}  
\begin{abstract}
The creation of various entangled states relies on quantum state engineering, which is essential for advancing quantum technologies. In this study, we show that genuine multipartite entangled states can be created in Rydberg atom arrays using a mobile atom, focusing on triangular and pyramidal geometries. This technique provides a complementary approach to traditional methods that rely on time-dependent detunings. Our approach capitalizes on the avoided level crossings in the energy spectrum, appearing as a function of the position of the mobile atom. We show that moving a single qubit in a triangular setup can create biseparable and tripartite entangled states from an initially unentangled state. Extending to the pyramidal configuration, we show that the mobile atom, upon excitation to the Rydberg state, effectively alters the detuning of the base atoms, a feature that can be utilized for state engineering. In particular, we discuss the preparation of doubly-excited cyclic states among qubits located at the base. These results could also have implications for other physical platforms that utilize long-range interactions, such as magnetic atoms and polar molecules.
\end{abstract}
\maketitle

\section{Introduction}
State engineering in synthetic quantum systems is essential for implementing quantum information protocols, simulating condensed matter physics, and various other applications in quantum technology  \cite{RevModPhys.73.357,RevModPhys.90.025004,RevModPhys.73.565}. The astonishing progress of state engineering in cold atoms dates back to the invention of trapping and cooling techniques \cite{RevModPhys.71.S253,Metcalf}. This progress continued with the realization of optical traps \cite{GRIMM200095}, the design of various trapping and lattice potentials \cite{Garraway_2016}, and, importantly, the tuning of inter-particle interactions \cite{RevModPhys.82.1225}. These innovations facilitated the realization and manipulation of Bose-Einstein condensates \cite{Stringari_BEC, Ueda2010FundamentalsAN, Pethick_Smith_2008}, degenerate Fermi gases \cite{RevModPhys.80.1215} and the study of quantum phase transitions in a highly controlled manner \cite{RevModPhys.80.885,doi:10.1126/science.aal3837,qsrv00, Lewenstein_QPT,blochrvw12}. Moreover, it has become possible to address atoms or ions in multiparticle setups individually \cite{PhysRevLett.96.063001,10.1063/1.3494526,PhysRevA.90.023415,PhysRevA.60.145, PhysRevLett.114.100503,PhysRevLett.114.113002,doi:10.1126/science.aah3752}. For instance, quantum-gas microscopy enables the extraction of atomic positions and internal states in a quantum gas, providing insights into spatial distributions and correlations \cite{Ott_2016,qsrv00}. Furthermore, the technique of atom-by-atom assembly has enabled the creation of defect-free atomic arrays \cite{doi:10.1126/science.aah3752,barre18, PhysRevLett.122.203601},  thus opening up numerous possibilities for exploring quantum physics. Currently, reconfigurable trapped atomic arrays \cite{10.1145/3508352.3549331,Bluvstein_2023,qian2024,Bluvstein2026} and ion crystals \cite{pinoion20,PhysRevX.13.041052}, where groups of qubits can be collectively transported to different spatial regions, are among the most promising quantum information architectures. These breakthroughs suggest that efficient quantum tomography of even exotic and highly entangled many-body states \cite{lanyon17} and scalable quantum computation \cite{largescaleQCions,PhysRevX.15.011040,schnauer2024,chiu2025} are now within reach.

\begin{figure}
  \centering
 \includegraphics[width=\columnwidth]{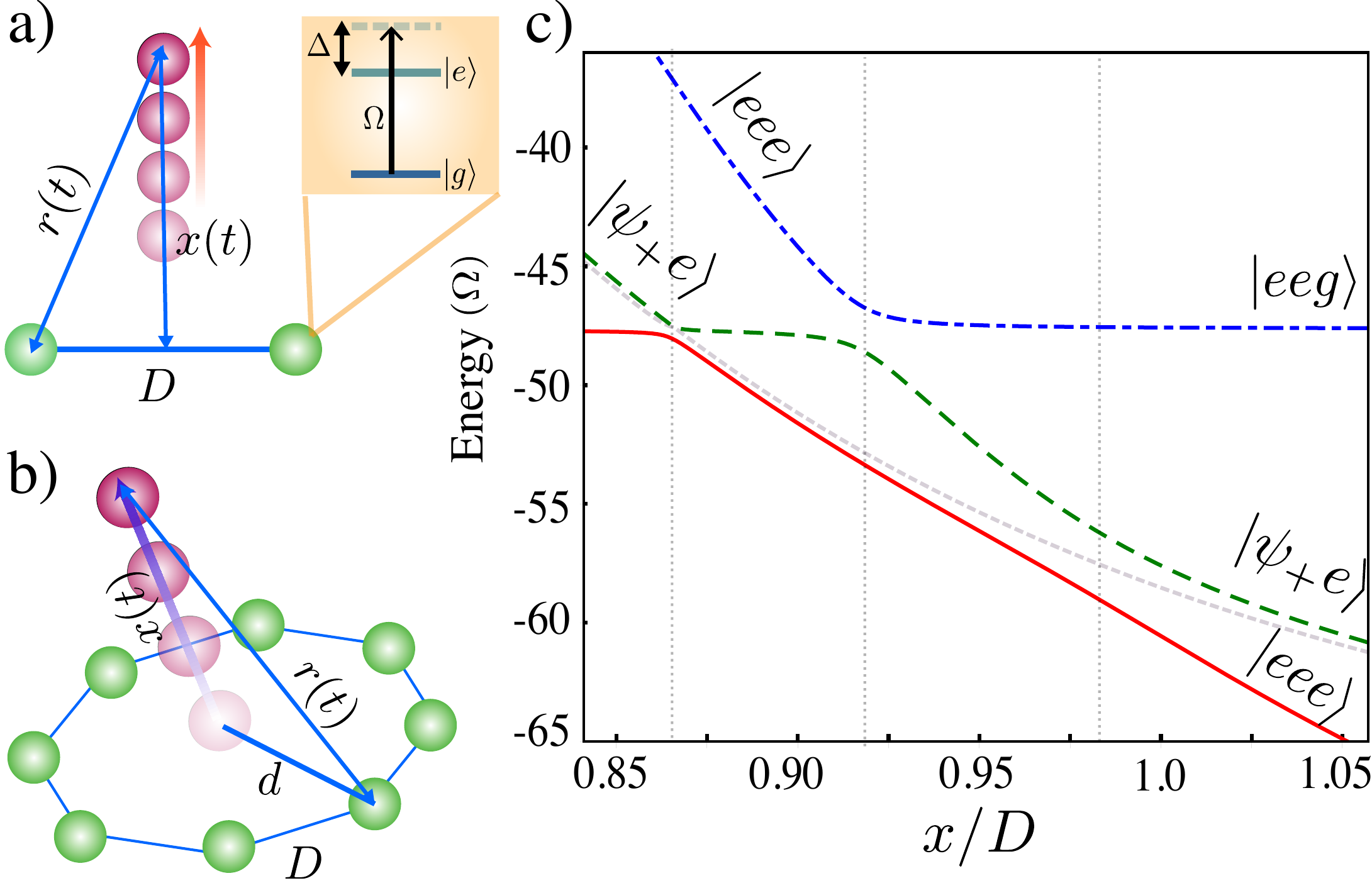}
  \caption{(Color online.) (a) The triangular and (b) the pyramidal arrangement of Rydberg atoms or qubits. The ground state $|g\rangle$ and the Rydberg state $|e\rangle$ form the qubit states. The mobile atom is shown to be moving away from the base, along $x(t)$. $D$ is the separation between the neighboring atoms in the base. (c) The energy level diagram of the triangular setup as a function of $x/D$, exhibiting avoided crossings, for $V_0=C_6/D^6=22.5\Omega$ and $\Delta=35\Omega$. The grey dashed line represents the irrelevant, antisymmetric $|\psi_-e\rangle$ state.}
\label{fig:combined_schematic}
\end{figure} 

Over the last two decades, neutral atom arrays have emerged as one of the most advanced and scalable platforms for quantum technology \cite{Pause_2024,chiu2025,hannah25,PRXQuantum.5.030316,PhysRevResearch.6.033104}. These setups are not only geometrically flexible but also highly versatile in controlling system parameters. They exhibit extremely strong interactions between atoms when excited to Rydberg states, enabling the exploration of highly entangled quantum states or phases \cite{Quantum-Info-Rydberg-Review-Saffman2010,Schauss_2018,Rydberg_Review_Rejish_2024,Browaeys-Rydberg-Review-NatPhys2020,Henriet2020quantumcomputing,10.1116/5.0036562,sylvain19,semeghi21}. Mostly, state engineering in Rydberg atomic arrays relies on time-dependent atom-light coupling parameters, such as detuning (the difference between the optical frequency and the atomic transition frequency) and Rabi frequency. These dynamical parameters facilitate transitions across various avoided crossings that appear as a function of detuning \cite{PhysRevLett.104.043002, doi:10.1126/science.1258351, Petrosyan_2016, PMID:29189778,PhysRevA.107.043311}. They can be either quenched or driven periodically, providing complete control over two-qubit states, including entangled states \cite{PhysRevA.103.023335,PhysRevLett.120.123204,PhysRevA.101.063415,Huanqian23,wu2025}. Generally, the effectiveness of these techniques relies on energy-level spacings. As the system size increases, the number of energy levels and crossings increases, which makes it challenging to maintain control over collective quantum states. Nevertheless, highly entangled multi-qubit states and gates have been successfully demonstrated \cite{PhysRevLett.123.170503,doi:10.1126/science.aax9743,caogate24, Bornet_2024,shaw24}. There remains a continuous demand for alternative methods to generate various entangled states, as different classes of multipartite entangled states \cite{PRXQuantum.5.040350,D_r_2000, Verstraete2002} serve distinct purposes in quantum information applications. For example, Greenberger-Horne-Zeilinger (GHZ) states are advantageous for ballistic quantum computing \cite{PhysRevLett.115.020502}, while the entanglement properties of $W$ and Dicke states, which are resilient to particle loss \cite{PhysRevA.63.020303, PhysRevLett.86.910}, are suitable for quantum communication and teleportation \cite{PhysRevLett.98.063604,PhysRevLett.103.020503,PhysRevLett.103.020504}.
 
In this work, we discuss an alternative method for engineering the quantum states of a Rydberg-atom array. Specifically, we show that a mobile atom within the Rydberg atom array can generate genuine multipartite entanglement \cite{RevModPhys.81.865,GUHNE20091,PRXQuantum.5.040350}. We consider triangular and pyramidal configurations of atoms with the mobile atom being at the apex (a vertex) of the pyramid (triangle). This study is motivated by a few experimental achievements, including recent ones in which a spatial light modulator and a crossed two-dimensional acousto-optic deflector are used to dynamically transport mobile qubits among stationary qubits \cite{Beugnon2007,BluvMobile22, Bluvstein2026}. Additionally, there have been recent developments in magic-wavelength optical tweezer trapping of rubidium Rydberg atoms \cite{Jahnson_25} and the recapture of atoms into a magic-wavelength optical lattice \cite{Voronova2026}. Strikingly, in our work, we identify avoided crossings in the multi-particle energy spectrum as a function of the position of the mobile atom, with the possibility to tune the number of avoided crossings using the atom-light detuning. Similar real-space avoided crossings between Rydberg potential energy surfaces are fundamental to various physical phenomena, such as the formation of dimers \cite{PhysRevLett.117.083401,PhysRevLett.88.133004,Overstreet2009,hollerith19}, trimers \cite{PhysRevLett.111.233003}, Rydberg-dressed soft-core interactions \cite{PhysRevLett.104.223002,PhysRevA.86.043403}, three-body interactions \cite{samajdar2026} and conical intersections \cite{PhysRevLett.106.153002, PhysRevLett.127.023003}. They are usually found at atom-atom separations on the order of a few micrometers or less. In our setup, we observe avoided crossings even at larger distances between the mobile atom and the stationary base, which can be easily controlled. Here, we show that by moving a single atom while keeping the rest of the atomic array intact, the entire system can be moved across avoided crossings, thereby inducing Landau-Zener (LZ) transitions, including adiabatic transitions \cite{IVAKHNENKO20231} between different multi-qubit states. We identify both direct (first-order) and second-order LZ transitions (LZTs) that can be employed to generate entanglement among the qubits. The second-order LZ transition is mediated through other far-detuned states. These LZTs generate genuine multipartite entanglement either across the entire setup or within a specific group of qubits. Population transfers with second-order LZ transitions have also been experimentally observed in transmons \cite{MLZT_Exp_Obs_Paraoanu_PRL2025}.

In the triangular geometry, the mobile qubit drives the whole system from a separable state to both biseparable and tripartite entangled states (including W and GHZ states), with further control over the dynamics achieved through an additional time-dependent Rabi frequency. The mobile atom also undergoes a transition in these cases, eventually getting entangled with the base of the triangle. In the case of the pyramidal configuration, we consider a setup consisting of eight qubits arranged at the base as a regular octagon, with the atom in the movable tweezer always remaining in a Rydberg state. In this scenario, the mobile atom effectively modifies the detuning of the base atoms, specifically allowing us to vary it over a certain range. Interestingly, as we show, this range can be controlled via the actual detuning, the interaction strength, or the spacing between the atoms in the base. Note that the scenarios we discussed for the triangular configuration cannot be simplified into an effective detuning model. Further, utilizing the ring-like structure of the base, we illustrate how to prepare the intriguing doubly-excited cyclic states \cite{Cyclic_states,Mozafari:2022tcb,PhysRevA.104.022426} among the qubits located at the base. Cyclic states in which not all atoms occupy the same state are multipartite entangled states that remain invariant under cyclic permutations and exhibit resilient genuine multipartite entanglement against particle loss or single-qubit measurements \cite{PhysRevA.104.022426}. Some cyclic states also form a subset of uniform quantum states \cite{9308148,9506863} and can be potentially useful for cyclic quantum error-correcting codes \cite{rspa.2000.0633}. Since a fully blockaded pyramidal base would support a singly-excited cyclic state \cite{PhysRevA.82.063404}, we focus on doubly-excited cyclic states, which are an equal coherent superposition of doubly-excited states. We confirm the formation of doubly-excited cyclic states via the two-point correlation function and entanglement entropy, which further reveals its genuine multipartite entanglement character.

The paper is structured as follows. The theoretical model and two different qubit configurations are discussed in Sec.~\ref{mset}. The avoided crossings and the preparation of different states including the multipartite entangled ones in the triangle configuration are discussed in Sec.~\ref{tcn}. The results for the pyramidal configuration are discussed in Sec.~\ref{pcn}. Finally, we summarize and provide an outlook in Sec.~\ref{co}.

\section{Model and setups}
\label{mset}
We consider two configurations of Rydberg atoms or qubits, arranged in either a triangular or pyramidal structure with a regular octagonal base [see Figs.~\ref{fig:combined_schematic}(a) and \ref{fig:combined_schematic}(b)]. The latter can be extended to any regular polygonal base. The mobile atom is positioned at the apex (a vertex) of the pyramid (triangle) and moved along an axis that is perpendicular to and centered on the base, maintaining an equal distance $r(t)$ from each qubit in the base. The light field, which couples the ground state $|g\rangle$ to the Rydberg state $|e\rangle$, can be chosen to propagate perpendicular to the displacement vector of the mobile atom to avoid Doppler effects. Let $D$ be the fixed distance between the neighboring atoms of the base and $x(t)$ be the separation of the mobile atom from the center of the base, which is quenched linearly at a rate, $v$. Considering the base atoms in the frozen gas limit and as long as the mobile atom wavepacket is sufficiently localized at all times, the system is described by the Hamiltonian  ($\hbar=1$),
\begin{equation}
       \hat{H}=-\sum_{i=1}^{N}\Delta_i\hat{\sigma}_{ee}^{i}  + \sum_{i=1}^{N}\Omega_i\hat{\sigma}_x^{i} + \sum_{i<j} V_{ij}(x(t))\hat{\sigma}_{ee}^{i}\hat{\sigma}_{ee}^{j},
       \label{eq:ham}
\end{equation}
where $N$ is the total number of qubits, including the mobile one, $\Delta_i$ and $\Omega_i$ are the detuning and Rabi frequency of the $i$th atom, and $\hat{\sigma}_x^i = \hat{\sigma}_{ge}^i + \hat{\sigma}_{eg}^i$ where $\hat\sigma_{ab}=|a\rangle\langle b|$ with $a, b\in\{g, e\}$. We consider van der Waals interactions, $V(R)=C_6/R^6$, between the Rydberg-excited atoms, where $R$ is the separation between two atoms and $C_6>0$ is the dispersion coefficient. The time dependence in $V_{ij}$ appears via the position $x(t)$ of the mobile atom. The dynamics of the system is obtained numerically by solving the Schr\"odinger equation: $i\partial_t|\psi(t)\rangle=\hat H|\psi(t)\rangle$.

\section{Triangular configuration}
\label{tcn}

\subsection{Avoided crossings}
\label{tacs}

Identifying avoided crossings in the energy spectrum as a function of $x$ is crucial for our analysis. The $x$-dependence of the energy spectrum arises from the Rydberg-Rydberg interaction (RRI) between the mobile atom and the base atoms.  The complete list of energy-level crossings, which become avoided crossings when $\Omega\neq 0$, of the triangular setup is provided in Table~\ref{t1av}. Since the energy of at least one of the states must depend on $x$, the qubit configurations in which the mobile atom is in the ground state, $\ket{g}$, can exhibit real-space energy level crossings only with those states in which the mobile atom and at least one of the stationary atoms are in the Rydberg state, $\ket{e}$. Away from the avoided crossings, we label the energy levels based on the dominant bare states. For instance, we show three such avoided crossings in Fig.~\ref{fig:combined_schematic}(c) that involve the bare states $|eee\rangle$, $|eeg\rangle$, $|ege\rangle$, and $|gee\rangle$, assuming that the third atom is the mobile qubit. Due to the triangular geometry, $|ege\rangle$ and $|gee\rangle$ are degenerate, and only the symmetric state, $|\psi_+e\rangle$ is relevant to us, where  $|\psi_+\rangle= (|ge\rangle + |eg\rangle)/\sqrt{2}$ is symmetric among the two stationary qubits. If we follow the state $|eeg\rangle$ in Fig.~\ref{fig:combined_schematic}(c), where the mobile atom is in the ground state, the system can cross two avoided crossings, resulting in LZ transitions to $|\psi_+e\rangle$ and $|eee\rangle$. The transition to $|\psi_+e\rangle$ is second-order and to $|eee\rangle$ is first-order in nature. The second-order LZT involves other off-resonant intermediate states through which the transition occurs. In Table~\ref{t1av}, the first four crossings result in first-order LZ transitions when the Rabi coupling is present. The remaining ones, except the $\ket{ggg}-\ket{eee}$ crossing, lead to second-order transitions. The positions of the higher-order avoided crossings may vary slightly from the actual level crossings due to the unequal Stark shifts experienced by each state. Finally, we note that the number of avoided crossings depends on $\Delta$.


\begin{table}
\begin{tabular}{|p{0.75cm} |p{2cm}|p{5.5cm}|}
\multicolumn{3}{c}{} \\
\hline
No. & Transition & Position \\
\hline
1 & $|\psi_+g\rangle-|\psi_+e\rangle$ & $x=\sqrt{(C_6/\Delta)^{1/3} - (D/2)^2}$  \\
\hline
2 & $|eeg\rangle-|eee\rangle$ & $x=\sqrt{(2C_6/\Delta)^{1/3}-(D/2)^2}$ \\
\hline
3 & $|gge\rangle-|\psi_+e\rangle$ & $x=\sqrt{(C_6/\Delta)^{1/3} - (D/2)^2}$  \\
\hline
4 & $|eee\rangle-|\psi_+e\rangle$ & $x=\sqrt{[C_6/(\Delta-V_0)]^{1/3}-(D/2)^2}$ \\
\hline
5 & $|ggg\rangle-|\psi_+e\rangle$ & $x= \sqrt{(C_6/2\Delta)^{1/3} - (D/2)^2}$  \\
\hline
6 & $|\psi_+g\rangle-|eee\rangle$ & $x=\sqrt{[2C_6/(2\Delta-V_0)]^{1/3}-(D/2)^2}$  \\
\hline
7 & $|eeg\rangle-|\psi_+e\rangle$ & $x=\sqrt{3}D/2$  \\
\hline
8 & $|eee\rangle-|gge\rangle$ & $x=\sqrt{[2C_6/(2\Delta-V_0)]^{1/3}-(D/2)^2}$ \\
\hline
9 & $|ggg\rangle-|eee\rangle$ & $x=\sqrt{[2C_6/(3\Delta-V_0)]^{1/3}-(D/2)^2}$  \\
\hline
\end{tabular} 
\caption{The complete list of real-space crossings ($\Omega=0$) in the triangular setup, considering only the symmetric states under the exchange of the two stationary atoms (first and second). When $\Omega\neq 0$, the first four crossings in the table lead to first-order, and the remaining lead to higher-order LZTs. The contributions from other weakly (Rabi) coupled states can slightly shift the value of $x$ at avoided crossings compared to that of the crossings.}
\label{t1av}
\end{table}

\begin{figure}
\includegraphics[width=\columnwidth]{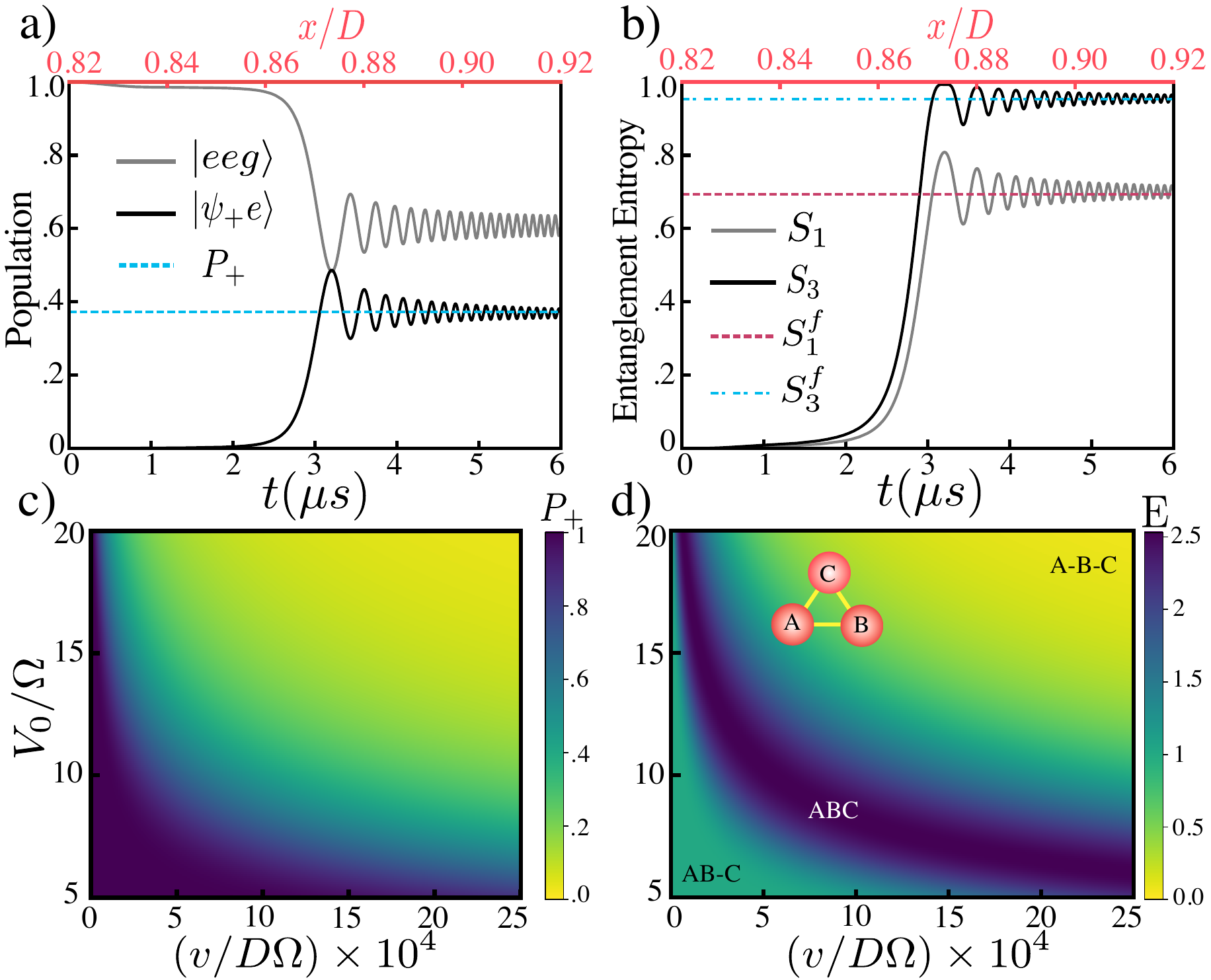}
    \caption{(a) Population and (b) entanglement entropy ($S_i$) dynamics in the triangular setup of $^{87}$Rb atoms for an initial state, $|eeg\rangle$, with $|e\rangle=|70S_{1/2}\rangle$ ($C_6=2\pi \times 863$ GHz$ \mu m^6$ and lifetime, $\tau=374 \mu$s \cite{SIBALIC2017319}), $\Delta=0$ and $D\sim 5.08\mu m$, such that $V_0= 2\pi \times 50$MHz. $\Omega$ is increased from zero to $2\pi \times 4$MHz over a period of $1 \mu$s as $\Omega (t \leq 1 \mu \text{s}) = 8t - 4t^2$ ($2\pi$MHz). Starting at $x=0.82D$, $x(t)$ is increased at a rate of $8.47\times 10^{-2}$ m/s across the $|eeg\rangle - |\psi_+e\rangle$ avoided crossing, which occurs around $x/D=\sqrt{3}/2\sim 0.866$. Dashed lines in (a) and (b) are provided by Eqs.~(\ref{eq:P_MLZT_eeg_psi+e_MT})-(\ref{ees2}). (c)  The population in $|\psi_+e\rangle$ as in Eq.~(\ref{eq:P_MLZT_eeg_psi+e_MT}) and (d) entanglement parameter, $E$, calculated using the analytical results in Eqs.~(\ref{ees1}) and (\ref{ees2}), as a function of the interaction strength $V_0$ and the quench rate, $v$.  In (d), A and B label the stationary qubits, C denotes the mobile qubit and three entanglement regimes: fully separable (A-B-C), biseparable (AB-C) and genuine tripartite (ABC), are identified.}
    \label{fig:2}
\end{figure}
 
 \subsection{Genuine tripartite-entangled states}

 \subsubsection{$\Delta\leq 0$}
When $\Delta\leq 0$, there is only one crossing ($\Omega=0$), which occurs between $|eeg\rangle$ and $|\psi_+e\rangle$ at $x=\sqrt{3}D/2$. To investigate the LZ dynamics, we initialize the three atoms in the state $|eeg\rangle$ and quench the position $x(t)$ of the mobile atom across the $|eeg\rangle-|\psi_+e\rangle$ avoided crossing ($\Omega\neq 0$). To reduce the non-adiabatic transitions to unwanted levels resulting from the Rabi-couplings, we also slowly increase $\Omega$ from zero to its final value, well before the system approaches the avoided crossing. The population dynamics shown in 
Fig.~\ref{fig:2}(a) captures the LZT from $|eeg\rangle$ to $|\psi_+e\rangle$ in the vicinity of $x/D\sim \sqrt{3}/2$. These two states are not directly coupled by the Rabi terms in Eq.~(\ref{eq:ham}) and the transition between them is facilitated by the intermediate states, $|eee\rangle$ and $|\psi_+g\rangle$. We obtain an analytical expression for the population of $|\psi_+e\rangle$ at $t\to\infty$ as,  
\begin{equation}
\label{eq:P_MLZT_eeg_psi+e_MT}
    P_+ = 1 - \exp\left(-\dfrac{\pi D \Omega^4}{3 \sqrt{3} V_0^3 v}\right),
\end{equation}
which is based on the original LZ formula (see Appendix \ref{sec:Appendix_Higher_Order_LZ}), where $V_0=C_6/D^6$. Equation~(\ref{eq:P_MLZT_eeg_psi+e_MT}) is in excellent agreement with the numerical results [see dashed line in Fig.~\ref{fig:2}(a)]. Note that Eq.~(\ref{eq:P_MLZT_eeg_psi+e_MT}), which is obtained in the limit $\Omega\ll V_0$, incorporates the corrections from the intermediate states, including $|gge\rangle$, which also becomes relevant in the vicinity of the avoided crossing. Additionally, Eq.~(\ref{eq:P_MLZT_eeg_psi+e_MT}) indicates that when $v \ll D\Omega (\Omega/V_0)^3$, a complete adiabatic transition occurs ($P_+\to 1$) [see Fig.~\ref{fig:2}(c)], leaving the two stationary qubits in a maximally entangled Bell state, while the mobile atom transitions from the ground state to the Rydberg state.

The correlation between the qubits after the LZ transition, and sufficiently away from the avoided crossing, is quantified using the entanglement entropy of each qubit, $S_i(t)=-\Tr[\hat\rho_i(t)\log_2\hat \rho_i(t)]$, as $t\to \infty$, where $\hat\rho_i(t)$ is the reduced density matrix of the $i$th qubit. Due to the symmetry between the stationary qubits, we have $S_1(t)=S_2(t)$. The entanglement dynamics for the population dynamics in Fig.~\ref{fig:2}(a) is shown in Fig.~\ref{fig:2}(b). Using Eq.~(\ref{eq:P_MLZT_eeg_psi+e_MT}), we  obtain analytical expressions for the final entanglement entropies as (see Appendix \ref{entclass}),
\begin{equation}
  S_{1,2}^f= -\frac{P_+}{2}\log_2\left(\frac{P_+}{2}\right) - \left(1-\frac{P_+}{2}\right)\log_2\left(1-\frac{P_+}{2}\right),
  \label{ees1}
\end{equation}
and
\begin{equation}
  S_3^f = - P_+\log_2(P_+) - (1-P_+)\log_2(1-P_+),
  \label{ees2}
\end{equation}
where $S_i^f=S_i(t=\infty)$, and they are in excellent agreement with the numerical results, shown by dashed lines in Fig.~\ref{fig:2}(b). The different entanglement regimes at the end of the dynamics are summarized in Fig.~\ref{fig:2}(d) as a function of interaction strength ($V_0=C_6/D^6$) and quench speed ($v$). They are identified using the quantity $E=S_1^fS_2^f + S_2^fS_3^f + S_3^fS_1^f$ [see Fig.~\ref{fig:2}(d)]. For the adiabatic quench, the final three-qubit state is the biseparable $|\psi_+e\rangle$ state with $E=1$, as discussed earlier, and the corresponding region is labeled as AB-C in Fig.~\ref{fig:2}(d). A and B denote the stationary qubits, while C represents the mobile qubit. In contrast, when both RRIs and the quench rate are high, the final state remains separable (A-B-C) with hardly any population in $|\psi_+e\rangle$ [see Fig.~\ref{fig:2}(c)]. In this case, only minimal entanglement ($E\sim 0$) is generated during the dynamics, as the system spends very little time near or at the avoided crossing. Notably, a region characterized by genuine tripartite entanglement (ABC), where $S_i^f\neq 0$ $\forall i$ \cite{D_r_2000}, emerges between AB-C and A-B-C regions. In the ABC region, we obtain a peak value of $E\approx 2.5$, corresponding to a state that is locally unitary (LU) equivalent to the three-qubit W-state. 

 \subsubsection{$\Delta > 0$}


\begin{figure}
\includegraphics[width=0.88\columnwidth]{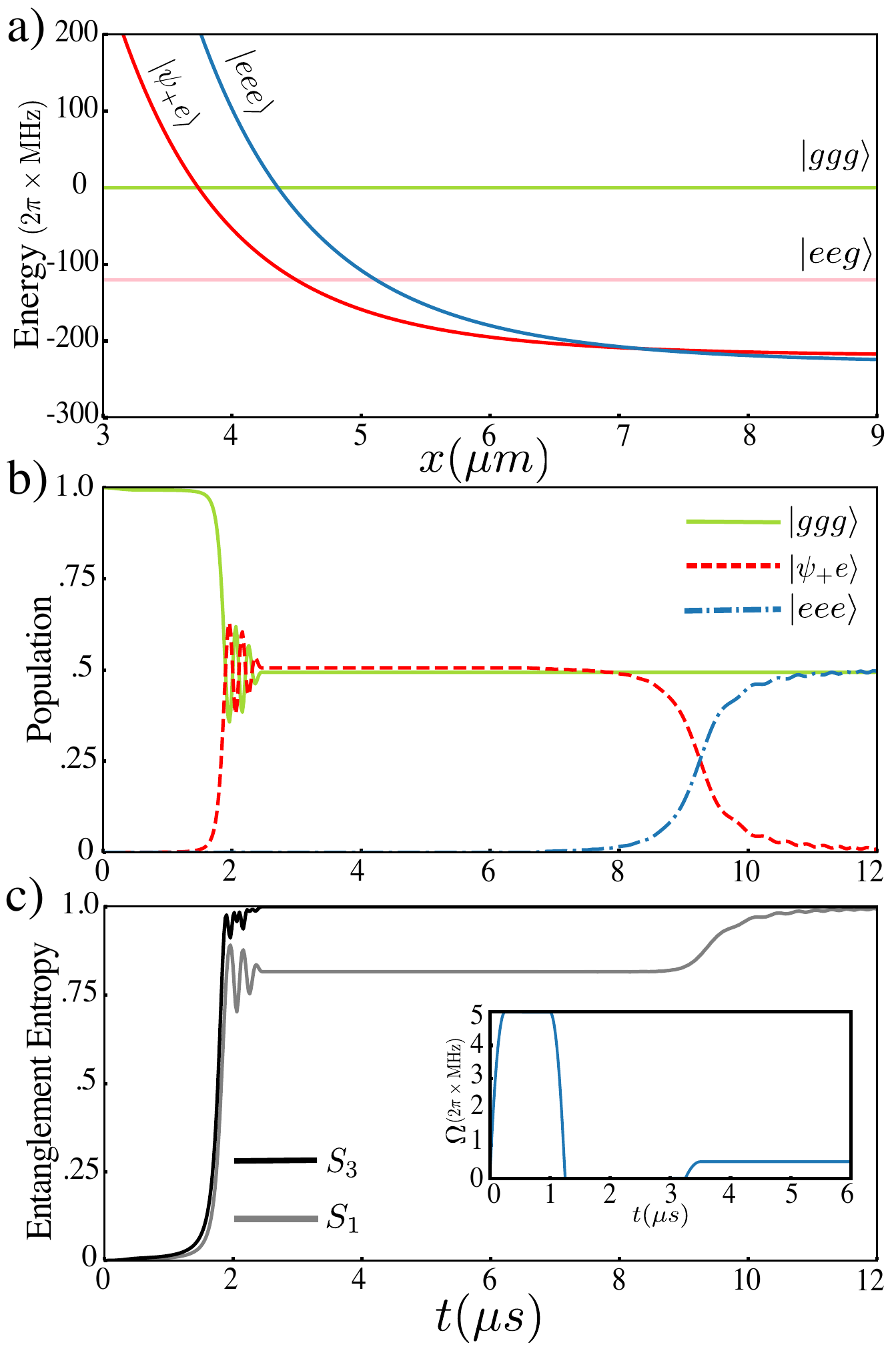}
    \caption{(a) Energy level diagram of the triangular arrangement of three $^{87}$Rb atoms as a function of the position, $x$, of the mobile atom for $\Delta=2\pi \times 110$MHz, $D\simeq5.19\mu \text{m}$, $|e\rangle=|75S_{1/2}\rangle$ ($C_6=2\pi \times 1948$ GHz$ \mu m^6$, $\tau = 464\mu$s), such that $V_0 = 2\pi \times 100$MHz, and $\Omega=0$ exhibiting multiple energy level crossings. (b) Population and (c) entanglement entropy ($S_i$) dynamics under a linear quench of $x(t)$ and a time-dependent $\Omega$. The Rabi frequency is varied from 0 to $\Omega = 2\pi \times 5$MHz in 0.5$\mu \text{s}$ as $\Omega (t) = 20 t (1-t)$ ($2\pi$MHz) [see the inset of (c)], then held constant at $\Omega = 5$MHz during $0.5 \mu \text{s} < t \leq 2 \mu \text{s}$. It is then ramped down to $\Omega = 0$ in 0.5$\mu \text{s}$ according to $\Omega (t) = 5 [1 - 4(t-12)^2]$ ($2\pi$MHz), and kept at zero for 4$\mu \text{s}$. Finally, it is ramped up to $\Omega = 0.5$MHz in 0.5$\mu \text{s}$ as $\Omega (t) = 2 (t-20)[1 - (t-20)]$ ($2\pi$MHz) and kept constant thereafter. The time dependence of $x(t)$ is as follows. For $t \leq 2 \mu \text{s}$, it is varied at a rate, $v \simeq 9.88 \times 10^{-2}$m/s from the initial position ($x = 3.56\mu$m), then held constant for 0.5$\mu$s, before  moving to $x = 6.22 \mu \text{m}$ in $4 \mu \text{s}$ at a speed of $v \simeq 6.17 \times 10^{-1}$m/s. Finally, the mobile atom is moved from $x = 6.22 \mu \text{m}$ to $x=8.09 \mu \text{m}$ at a speed of $v \simeq 3.40 \times 10^{-1}$m/s.} 
    \label{Fig:3}
\end{figure}


For $\Delta>0$, the interplay between detuning and RRIs leads to multiple avoided crossings as listed in Table~\ref{t1av}, which opens up more possibilities to engineer the three-qubit states using the mobile atom. For instance, we show how to create a state, which is LU equivalent to the three-qubit GHZ state, starting from $|ggg\rangle$, utilizing the level crossings shown in Fig.~\ref{Fig:3}(a) along with a time-dependent Rabi coupling. First, we vary $x$ such that the system traverses the $|ggg\rangle$-$|\psi_+e\rangle$ avoided crossing, which is located approximately at $x= D \sqrt{(V_0/2\Delta)^{1/3} - (1/4)}\sim 0.72 D$. Simultaneously, we ramp up the Rabi frequency as shown in the inset of Fig.~\ref{Fig:3}(c). We choose the quench rate of $x$ as (see Appendix~\ref{sec:SM_GHZ}), 
\begin{equation}
    v = \dfrac{4 \pi \Omega^4 D \left( V_0/2\Delta\right)^{1/3}}{3 (\ln{2}) \Delta^3 \sqrt{\left( V_0/2\Delta\right)^{1/3} - 1/4}},
\end{equation}
ensuring that half of the population gets transferred to $|\psi_+e\rangle$ as shown in Fig.~\ref{Fig:3}(b). At this point, we have already generated a multipartite entangled state, which is confirmed by Fig.~\ref{Fig:3}(c), where $S_i\neq 0 ~ ~ \forall i$. Next, the Rabi coupling is ramped down to zero, and the mobile atom is moved to a position ($x=1.2 D$), in the vicinity of the  
$|\psi_+e\rangle$-$|eee\rangle$ avoided crossing. In the subsequent step, the Rabi coupling is ramped up again, but to a lower value to minimize unwanted mixing with nearby states. A final adiabatic sweep of $x$ across the $|\psi_+e\rangle$-$|eee\rangle$ avoided crossing ensures complete population transfer from $|\psi_+e\rangle$ to $|eee\rangle$. The final state is found to be of the form $(|ggg\rangle+ e^{i\phi(t)}|eee\rangle)/\sqrt{2}$, for which $S_i^f\sim 1$ $\forall i$, and is an LU equivalent of the GHZ state.

\section{Pyramidal configuration}
\label{pcn}
Having demonstrated that a mobile atom can be used as a tool to engineer three-qubit quantum states, we now extend our analysis to a pyramidal geometry featuring eight stationary atoms at its base [see Fig.~\ref{fig:combined_schematic}(b)]. Compared to the triangular geometry, the pyramidal setup exhibits more avoided crossings. In the following, we establish that the mobile atom can also provide a complementary approach to traditional methods that use time-dependent detunings for quantum state engineering. To do so, we assume that the mobile atom, which is positioned at the apex of the pyramid, remains in the Rydberg state at all times and is unaffected by the laser field that couples the ground state to the Rydberg state of the base atoms. In that case and assuming all atoms in the base experience a detuning, $\Delta$, and Rabi frequency, $\Omega$, the Hamiltonian of the system can be rewritten as,  
\begin{equation}
\hat{H} = - \Delta_{\rm{eff}}(t) \sum\limits_{i=1}^{N_b} \hat{\sigma}_{ee}^i + \Omega \sum\limits_{i=1}^{N_b} \hat{\sigma}^i_x + \sum\limits_{i<j}^{N_b} V_{ij} \hat{\sigma}_{ee}^i \hat{\sigma}_{ee}^j
\label{hbpyr}
\end{equation}
where $N_b=N-1$ is the number of atoms at the base. Thus, the effect of the mobile atom being in the Rydberg state at all times is to introduce an effective detuning, $\Delta_{\rm{eff}} = \Delta-C_6/r^6$ with $r^2(t)=x^2(t)+d^2$ and $d=D/[2\sin(\pi/N_b)]$ [see Fig.~\ref{fig:combined_schematic}(b)], which accounts for the RRIs between the mobile atom and the base atoms. It is important to point out that in the scenarios we discussed for the three qubits in the previous section, where the mobile atom also undergoes a transition, the quenching of $x$ cannot simply be replaced by an effective detuning for the base atoms.

The effective detuning in Eq.~(\ref{hbpyr}) is not merely a quenching parameter but has additional features. For instance, it possesses a restricted range over which it can be varied, which depends on the geometry of the atom array. In the pyramidal case, this range is $\Delta-64V_0\sin^6(\pi/N_b)\leq \Delta_{\rm{eff}}\leq \Delta$, with the lower limit occurring when the position of the mobile atom is at the center of the polygonal base, while the upper limit is approached as $x\to \infty$. If we increase $N_b$ while keeping $D$ fixed to accommodate more atoms at the base, it is necessary to increase $d$ also, which reduces the effect of the mobile atom for a fixed $x$. Consequently, increasing $N_b$ limits the range over which $\Delta_{\rm{eff}}$ can be varied using the mobile atom. Due to the obtained range of $\Delta_{\rm{eff}}$ as the position is varied, the mobile atom can be utilized to fine-tune the detuning in Rydberg atom arrays once it is excited to the Rydberg state. Moreover, after carefully choosing $\Delta$, this range of $\Delta_{\rm{eff}}$ enables us to selectively target a transition across the entire range of the sweep parameter, $x$. This is not feasible with a pure detuning sweep, as a sweep window that exceeds this range of $\Delta_{\rm{eff}}$ may make the desired dynamics vulnerable to the effects of other avoided crossings. If the mobile atom is in the ground state, $\Delta_{\rm{eff}}=\Delta$ remains constant at all times. 

\subsection{Cyclic state with nearest-neighbor excitations}
\label{pcsnn}

\begin{figure}
\includegraphics[width=\columnwidth]{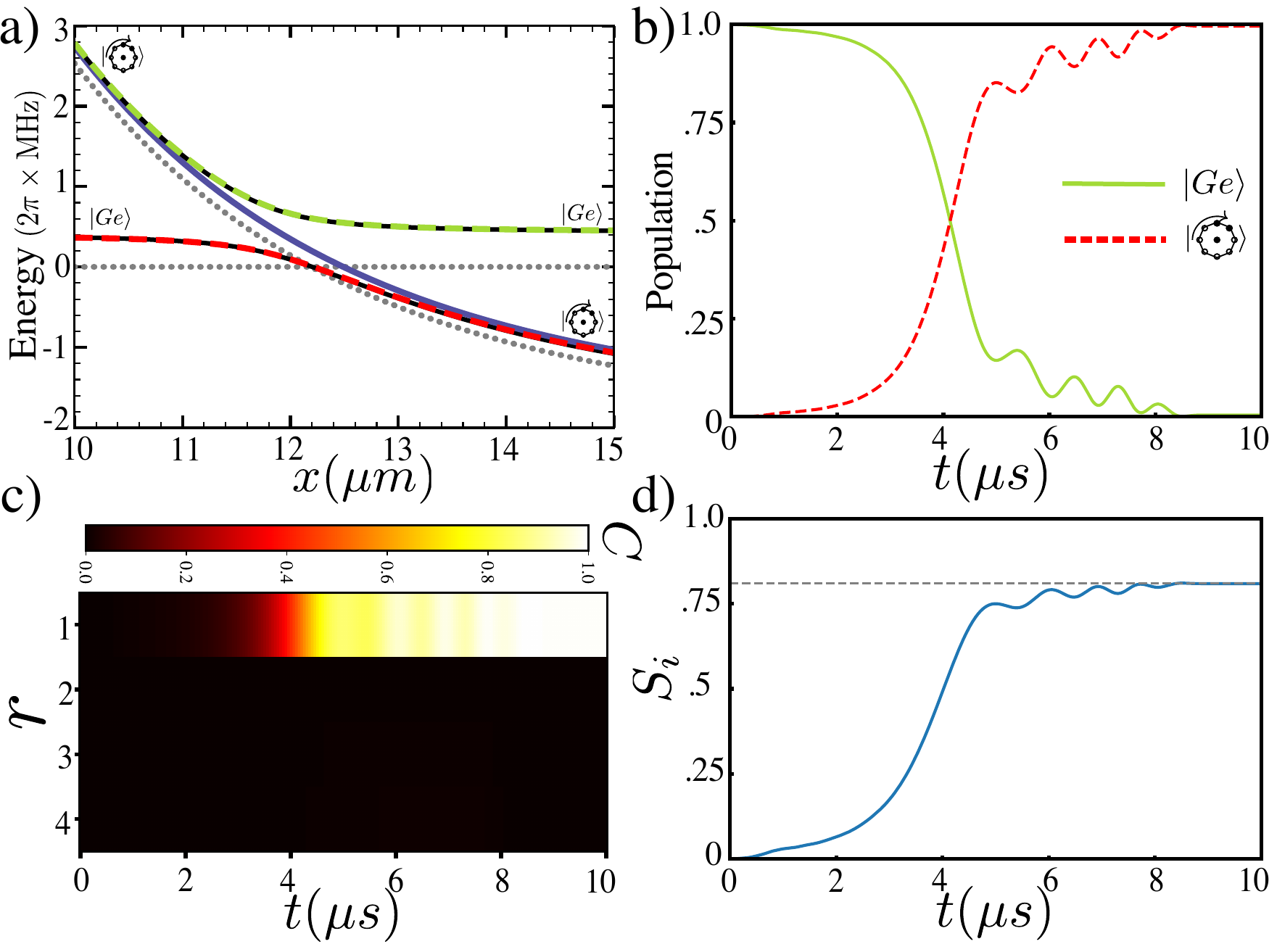}
    \caption{(a) Energy levels as a function of mobile atom position, $x$, for $N_b=8$, $\Delta = 2\pi \times 126$MHz, $\Omega = 2\pi \times 2.5$MHz, $D \simeq 5.69 \mu$m and $\ket{e} = \ket{85 S_{1/2}}$ ($C_6 = 2\pi \times 8466$GHz$\mu m^6$,  $\tau=686\mu$s), such that $V_0 = 2\pi \times 250$MHz. The dotted lines indicate the energies when $\Omega=0$ and they exhibit a level crossing at $x=12.19\mu$m, where the $x$-independent level is $\ket{Ge}$ and the $x$-dependent level represents an eigensubspace (8-fold degeneracy) of states with nearest-neighbor Rydberg excitations among the atoms in the base. For $\Omega\neq 0$ (black solid lines), the crossing becomes an avoided crossing, which involves the states $\ket{Ge}$ and $|\protect\WhateverYouMayDesireE{{2,1}}\rangle$. The exact energy eigenvalues are in excellent agreement with the results of the effective Hamiltonian in Eq.~(\ref{eq:eff_Ham_Ge_cycNN}) (dashed-lines). The solid line between $\ket{Ge}$ and $|\protect\WhateverYouMayDesireE{{2,1}}\rangle$ represents the seven quasi-degenerate collective doubly-excited   states. For the range of $x$ in (a), the effective detuning $\Delta_{\rm{eff}}$ varies from 123.74MHz to 125.62 ($2\pi$MHz). (b)-(d) The dynamics of the populations, correlation ($C$) and the entanglement entropy ($S_i$) of a qubit in the base, for an initial state, $\ket{Ge}$, under the effect of time-dependent $x$ and $\Omega$. $x(t)$ is linearly varied from $x = 9.10 \mu$m to $x = 15.36 \mu$m during $0<t\leq 9\mu$s. $\Omega$ is ramped up to $2\pi \times $2.5MHz in 1$\mu$s as $\Omega (t) = 5 t - 2.5t^2$ ($2\pi$MHz) and is ramped down to 0 in the interval, $7 \mu\text{s} \leq t \leq 9 \mu\text{s}$ as $\Omega (t) = 2.5[1 - 0.25 (t-7)^2]$ ($2\pi$MHz). Thereafter, from $t = 9 \mu$s, the mobile atom is kept stationary at $x = 15.36 \mu$m and $\Omega = 0$. The dashed line in (d) depicts $S_i\simeq 0.81 \ \ \forall i$, of the cyclic state, $|\protect\WhateverYouMayDesireE{{2,1}}\rangle$.} 
    \label{fig:4}
\end{figure}

Starting from $\ket{ggg\cdots}\otimes\ket{e}=\ket{Ge}$, where all the atoms in the base are in the ground state and the mobile atom is in the Rydberg state, we prepare the cyclic state, 
\begin{eqnarray}
|\WhateverYouMayDesireE{{2,1}}\rangle=\frac{1}{\sqrt{N_b}}\left(\sum_{i=1}^{N_b}|i, i+1\rangle\right) \otimes|e\rangle, 
     \label{eqstate1}
\end{eqnarray}
among the base atoms of the pyramid with $i + N_b \equiv i$, while the mobile atom remains in the Rydberg state. Although we have performed the calculations with eight qubits in the base, the approach is extendable to larger sizes. The cyclic state in Eq.~(\ref{eqstate1}) represents an equal and symmetric superposition of $N_b$ doubly-excited states, where the excitations occupy nearest-neighbor sites ($|i,i+1\rangle=|g^{1}...g^{i-1}e^{i}e^{i+1}g^{i+2}...g^{N_b}\rangle$). First, we identify the avoided crossing involving $\ket{Ge}$ and the cyclic state $|\WhateverYouMayDesireE{{2,1}}\rangle$  as a function of the position of the mobile atom, or equivalently, the effective detuning [see Fig.~\ref{fig:4}(a)]. The whole process now begins by exciting the mobile atom to the Rydberg state, followed by quenching its position so that the system traverses the avoided crossing. Note that the actual level crossing when $\Omega=0$ occurs between $\ket{Ge}$ and an eigen subspace spanned by the states $|i,i+1\rangle$, shown by dotted lines in Fig.~\ref{fig:4}(a). This crossing occurs at $\Delta_{\rm{eff}}^1= V_0/2$, or equivalently at,
\begin{equation}\label{eqx_c_NN}
    x_c = D\left[\left( \dfrac{2V_0}{2\Delta - V_0} \right)^{1/3} - \dfrac{1}{4 \sin^2 \left(\pi/N_b\right)}\right]^{1/2}.
\end{equation}
Since $\Delta_{\rm{eff}}$ has an upper ($\Delta$) and a lower [$\Delta-64 V_0 \sin^6 (\pi/N_b)$] limit, we have to choose $\Delta$ to be sufficiently larger than $V_0/2$ while also ensuring it is sufficiently smaller than $V_0/2 + 64 V_0 \sin^6 (\pi/N_b)$, to effectively utilize the LZ transition between $\ket{Ge}$ and $|\WhateverYouMayDesireE{{2,1}}\rangle$ at $V_0/2$.

As we have done for the triangular case, to minimize the non-adiabatic effects, we switch on the Rabi couplings over a finite period. The Rabi couplings have two effects; first, away from the avoided crossing, they mix the doubly-excited states, which partially lifts the eight-fold degeneracy. In particular, it leads to the emergence of the cyclic state $|\WhateverYouMayDesireE{{2,1}}\rangle$  and seven quasi-degenerate states [shown altogether by a thick solid line between $\ket{Ge}$ and $|\WhateverYouMayDesireE{{2,1}}\rangle$ in Fig.~\ref{fig:4}(a)]. Each of the seven quasi-degenerate states is a distinct superposition of the doubly-excited states. Secondly, the Rabi couplings lead to the appearance of an avoided crossing near $x\sim x_c$, between states that asymptotically converge to $\ket{Ge}$ and the cyclic state, $|\WhateverYouMayDesireE{{2,1}}\rangle$, shown by dashed lines in Fig.~\ref{fig:4}(a). Since the Rabi terms do not directly couple $\ket{Ge}$ and $|\WhateverYouMayDesireE{{2,1}}\rangle$, the LZT between them, shown in Fig.~\ref{fig:4}(b), is mediated through $\ket{We}$ in which the atoms in the base occupy an eight-qubit state given by $\ket{W} = (1/\sqrt{N_b}) \sum\limits_{i=1}^{N_b} \ket{g^1 \hdots g^{i-1} e^i g^{i+1} \hdots g^{N_b}}$. By adiabatically eliminating $\ket{We}$ (and also incorporating the corrections from other far-detuned states), this second-order LZT in the subspace of $\ket{Ge}$ and $|\WhateverYouMayDesireE{{2,1}}\rangle$ is described by an effective two-level Hamiltonian (see Appendix~\ref{sec:CycStatn}), 
\begin{widetext}  \begin{equation}\label{eq:eff_Ham_Ge_cycNN}
 \hat{H}_{\text{eff}}^{(2)} = \begin{pmatrix}
            \dfrac{2N_b \Omega^2}{V_0} & \dfrac{4\sqrt{N_b} \Omega^2}{V_0} \\
            \dfrac{4\sqrt{N_b} \Omega^2}{V_0} \ \ \ \ \ \ \ \  & - 2\Delta + V_0 + \dfrac{2V_0}{[(x/D)^2 + 1/4\sin^2(\pi/N_b)]^3} + \dfrac{8 \Omega^2}{V_0} + \Sigma^{(3)}
        \end{pmatrix},
    \end{equation}
\end{widetext}
where 
\begin{align}
    \Sigma^{(3)} &= - \dfrac{4\Omega^2}{(C_6/r_{2}^6) + (V_0/2)} \nonumber \\
    &- \sum\limits_{\substack{m = 3}}^{N_b-2} \dfrac{\Omega^2}{(C_6/r_m^6) + (C_6/r_{m-1}^6) - (V_0/2)} 
\end{align}
is the energy shift to $\WhateverYouMayDesireE{{1,2}}$ arising from the coupling to triply-excited states on the base where at least one pair of excitations are nearest-neighbors and $r_n = D \sin(n\pi/N_b)/\sin(\pi/N_b)$ is the distance between two Rydberg excited atoms on the base that are $n$ sites apart. The diagonal elements in the effective Hamiltonian imply that, away from the avoided crossing, both states experience Stark shifts that can slightly modify the transition point compared to the actual level crossing. The eigenvalues of this effective Hamiltonian, shown by dashed lines in Fig.~\ref{fig:4}(a), are in excellent agreement with the exact numerical values. Again, using the LZ formula, we get the transition probability as,
\begin{equation}
\begin{split}
P_{Ge\rightarrow \WhateverYouMayDesireE{{1,2}}}
&=1 - \exp\!\Bigl[
   \frac{-16 N_b\pi\,\Omega^4\,D^{2}}
        {3\,V_0^2\,v\,x_c\,\bigl(2\Delta - V_0\bigr)} \\ 
&\quad\times
   \Bigl(\frac{2\,V_0}{2\Delta - V_0}\Bigr)^{1/3}
\Bigr],
\end{split}
\label{equation: P_MLZT_for_Ge_NN}
\end{equation}
which is also in excellent agreement with the exact numerical calculations. Once the system is driven past the avoided crossing, $\Omega$ is gradually decreased to zero and the mobile atom is kept stationary, realizing a pure cyclic state among the qubits at the base of the pyramid. The presence of two excitations among the qubits in the base is further confirmed from the dynamics of the two-point correlation function, $C(r) = \langle \sum\limits_{i=1}^{N_b} \hat{\sigma}_{ee}^{(i)} \hat{\sigma}_{ee}^{(i+r)} \rangle$ [see Fig.~{\ref{fig:4}(c)}], which exhibits a peak at $r=1$ after half the runtime (after which the avoided crossing has been traversed). In Fig.~\ref{fig:4}(d), we show the dynamics of the entanglement entropy of a single qubit ($S_i$) located at the $i$th site of the base, which is identical for all qubits. $S_i$ is zero initially ($t=0$) and increases over time, eventually saturating at a value expected for the cyclic state ($S_i\sim 0.81$). Moreover, it can be verified that the entanglement entropy for any bipartition of the atoms at the base exceeds the value of $0.81$ for the cyclic state, thereby confirming the presence of genuine multi-particle entanglement. Even though the analytical solution in Eq.~(\ref{equation: P_MLZT_for_Ge_NN}) implies that a higher $N_b$ favors a better fidelity for the cyclic state preparation, this is not very straightforward. An increase in $N_b$ simultaneously further restricts the range of $\Delta_{\rm{eff}}$, hence, a perfect LZ transition becomes increasingly difficult.  

\subsection{Other doubly-excited cyclic states}

A detailed discussion on the preparation of a cyclic state in which the two excitations are separated by $n-1$ ground-state atoms at the base, labeled by $\ket{\psi_{2+}(n)}$, is provided in Appendix~\ref{sec:CycStatn}. Here, we briefly summarize the key points. The energy level crossing between $\ket{Ge}$ and $\ket{\psi_{2+}(n)}$ occurs at $\Delta_{\rm{eff}}^n = C_6/2r_n^6$, or equivalently at
\begin{equation}
    x_c (n) =D \left[\left( \dfrac{2V_0}{ 2\Delta - C_6/r_n^6} \right)^{1/3} - \dfrac{1}{4 \sin^2 (\pi/N_b)}\right]^{1/2},\label{equation:x_c_n}
\end{equation} 
where $r_n=D \sin (n\pi/N_b)/\sin(\pi/N_b)$, assuming that the detuning, $\Delta$, is sufficiently larger than $C_6/2r_n^6$, while keeping it sufficiently smaller than $C_6/2r_n^6 + 64 V_0 \sin^6 (\pi/N_b)$. As $n$ increases, the RRI between the excitations at the base decreases, and consequently the corresponding level crossings become closer and closer, making the dynamical creation of these states increasingly difficult. 


\section{Summary and outlook} 
\label{co}
In summary, we showed that moving a qubit within Rydberg-atom arrays can induce LZ transitions between many-body configurations, thereby generating genuine multipartite entanglement. We have shown that a mobile atom can serve as an alternative tool for quantum-state engineering in Rydberg-atom arrays. In particular, we demonstrated that various entanglement regimes can be accessed in a three-qubit triangular setup. Once the mobile atom is excited to the Rydberg state, it can also help fine-tune the detuning, enabling us to address very specific transitions. The latter has been exploited to create multipartite, doubly-excited cyclic states at the base of a pyramid, starting from a product state where all atoms are in their ground states. Our analysis indicates that dynamically preparing doubly-excited cyclic states with nearest-neighbor excitations is easier than creating cyclic states in which the excitations are separated by ground-state atoms. Our results enhance the versatility of Rydberg-atom arrays for quantum control and provide additional scenarios for studying fundamental questions, such as how manipulating external degrees of freedom can create correlations between qubits through internal states. Our study opens up additional possibilities for physical implementations of cyclic quantum states using Rydberg setups. Furthermore, the above analysis can be easily extended to cyclic states involving more than two Rydberg-excited atoms at the base of the pyramid, including transitions from one cyclic state to another and transitions in which the mobile atom also becomes entangled with the base atoms. In the latter case, we cannot simply replace the effect of the mobile atom with an effective detuning for the base atoms. These studies involve quenching the position of the mobile atom over a distance of a few micrometers, which is well within the range for maintaining a homogeneous field using a top-hat Rydberg laser beam, where the latter is on the order of $10 - 100 \ \mu m$ \cite{Lukin_256Qbits_Nature2021, Bluvstein2026, Evered_2023}. Additionally, since a mobile atom can manipulate the detuning, it can be used to induce blockade or antiblockade in Rydberg arrays. Although our analysis focuses on scenarios where the mobile atom moves along a symmetric axis—keeping equal distances from each atom in the base—it is possible to break this symmetry. By doing so, we can selectively excite certain atoms in the base to the Rydberg state, thereby enabling controlled engineering and local operations within Rydberg-atom arrays. We also anticipate that mobile atoms can facilitate the study of interesting non-equilibrium dynamics. 

\section{Acknowledgments}
This work was supported by ‘An initiative under the National Quantum Mission (NQM) of Department of Science and Technology (DST),’ Government of India. We thank National Supercomputing Mission (NSM) for providing computing resources of ‘PARAM Brahma’ at IISER Pune, which is implemented by C-DAC and supported by the Ministry of Electronics and Information Technology (MeitY) and Department of Science and Technology (DST), Government of India. SS acknowledges funding support from the Senior Research Fellowship (SRF) awarded by the University Grants Commission (UGC), India. KV acknowledges support from the Swiss National Science Foundation through Project No. CRSII 222812/1.


\appendix
\section{Triangular setup: Higher-order Landau-Zener transitions}
\label{sec:Appendix_Higher_Order_LZ}
First, we discuss a general framework of our approach to incorporate the effect of intermediate states in the LZT probability between two states. Let $\ket{n_1^{(0)}}$ and $\ket{n_2^{(0)}}$ be the two eigenstates of $\hat{H}_0(q)$ with energies $E_{n_1}^{(0)} (q)$ and $E_{n_2}^{(0)} (q)$, respectively. We assume that they exhibit a level crossing at $q=q_c$, where the system parameter $q(t)$ is varying linearly in time. The level crossing transforms into a higher-order avoided crossing upon adding $\hat{V}$ to the Hamiltonian, where the transition between $\ket{n_1^{(0)}}$ and $\ket{n_2^{(0)}}$ is mediated through very far-detuned states. Incorporating the effects of these far-detuned states, we can obtain an effective Hamiltonian describing the dynamics in the degenerate space of $\ket{n_1^{(0)}}$ and $\ket{n_2^{(0)}}$ at the avoided crossing, up to the leading order in $\hat V$ that couples $\ket{n_1^{(0)}}$ and $\ket{n_2^{(0)}}$. In our work, we encounter at most second-order transitions, for which we obtain \cite{Landau:1991wop, BRAVYI20112793}
\begin{equation}\label{equation:DPT_Heff}
\begin{split}
\hat{H}^{(k)}_{\text{eff}} = \hat{H}_0 + \hat{P} \hat{V} \hat{P} + \sum_{\ket{m^{(0)}}} \hat{P} \hat{V} \dfrac{\ket{m^{(0)}}\bra{m^{(0)}}}{E^{(0)}_n - E^{(0)}_m}\hat{V} \hat{P},
\end{split}
\end{equation}
where $\hat{P} = \sum\limits_{i=1,2} \ket{n_i^{(0)}}\bra{n_i^{(0)}}$, $E_n^{(0)} = E_{n_1}^{(0)} (q_c) = E_{n_2}^{(0)} (q_c)$ and $\{\ket{m_i^{(0)}}\}$ is the set of states coupled by $\hat V$ in the leading order $k$ and energetically far away from $\ket{n_1^{(0)}}$ and $\ket{n_2^{(0)}}$. The effective Hamiltonian for higher-order transitions can similarly be obtained \cite{Landau:1991wop, BRAVYI20112793}. Having obtained the effective Hamiltonian, now we can use the LZ formula for the effective model and obtain the transition probability as, $P_{n_1\rightarrow n_2} = 1-e^{-2\pi\Gamma}$, where
\begin{equation}\label{equation:P_MLZT}
\begin{split}
\Gamma = \frac{a^2}{\dot{q}|\partial_q(E^0_{n_1}(q) - E^0_{n_2}(q))|_{q=q_c}}
\end{split}
\end{equation}
with $a = \bra{n^{(0)}_1}\hat{H}^{(k)}_{\text{eff}} \ket{n^{(0)}_2}$.

The above formalism can be applied to the second-order LZ transition between the states $|eeg\rangle$ and $|\psi_+e\rangle$ upon the quenching of the mobile atom position. The transition between these two is mediated through the states, $|eee\rangle$ and $|\psi_+g\rangle$, with an additional energy shift to $\ket{\psi_+ e}$ received from $\ket{gge}$. When $\Omega=0$, $\ket{eeg}$ and $\ket{\psi_+ e}$ exhibit a crossing at $x = x_c=\sqrt{3}D/2$. Following the procedure discussed above and incorporating the corrections up to the second order, we arrive at an effective two-level Hamiltonian in the basis $\{\ket{eeg}, \ket{\psi_+ e}\}$, describing the dynamics in the vicinity of $x\sim x_c$, as
\begin{equation}
    \hat{H}_{\text{eff}}^{(2)} = \begin{pmatrix}
        V_0 + 3\Omega^2/2V_0 & \Omega^2/\sqrt{2} V_0 \\ \Omega^2/\sqrt{2} V_0 & 2\Omega^2/V_0+V_0/\left[ (1/4) + (x/D)^2 \right]^3 
    \end{pmatrix}.
\end{equation}
 The Hamiltonian, $\hat{H}_{\text{eff}}^{(2)}$, accurately describes the dynamics across the $\ket{eeg}-\ket{\psi_+ e}$ transition as long as $V_0\gg\Omega$. We see that the level shifts (diagonal elements) from the second order corrections are not equal for these two states, resulting in a slight shift in the position of the avoided crossing (the position of the minimum energy difference), compared to the level crossing point, $x_c$, obtained for $\Omega=0$. The energy gap between the eigenvalues of $\hat{H}_{\text{eff}}^{(2)}$ is minimized when its diagonal elements become equal, which occurs at,
\begin{eqnarray}
    x_c^{(2)}& =& D \sqrt{\left( \dfrac{1}{1 - \Omega^2/2V_0^2} \right)^{1/3} - \dfrac{1}{4}} \nonumber \\ &&\simeq x_c + \dfrac{D}{6 \sqrt{3}}\left(\frac{\Omega}{V_0}\right)^2 + \mathcal{O} \left[\left( \frac{\Omega}{V_0}\right)^4\right].
\label{equation:New_crossing_POC_MLZT}   
\end{eqnarray}
Starting in $\ket{eeg}$, the population in $\ket{\psi_+ e}$ far away from the avoided crossing is obtained using Eq.~(\ref{equation:P_MLZT}) and is,
\begin{equation}
\label{eq:P_MLZT_eeg_psi+e}
    P_+ = 1 - \exp\left(-\dfrac{\pi D \Omega^4}{3 \sqrt{3} V_0^3 v}\right)
\end{equation}
where $v = dx/dt$ is the sweep rate, and we have used $|d[E_{eeg}^{(0)} - E_{\psi_+ e}^{(0)}]/dx| = [3V_0 (2x/D^2)/((1/4)+(x/D)^2)^4] = 3\sqrt{3} V_0/D$ at $x=x_c$. Note that if we use $x_c^{(2)}$ instead of $x_c$, the correction to $P_+$ is negligible, and hence, Eq.~(\ref{eq:P_MLZT_eeg_psi+e}) is a good approximation to the numerical results as long as $V_0/\Omega\gg 1$. 

\section{Triangular setup: Entanglement Classification}
\label{entclass}
As demonstrated in the main text, it is possible to achieve biseparable and tripartite entangled states from a product state by quenching the position of the mobile atom across the avoided crossing between the states $|eeg\rangle$ and $|\psi_+e\rangle$. To classify this entanglement, we introduced a quantity, $E = S_1^f S_2^f + S_2^f S_3^f + S_3^f S_1^f$, where $S_i^f = - \text{Tr} [\hat{\rho}_i^f \log_2 \hat{\rho}_i^f]$ is the entanglement entropy of the $i$th qubit with $\hat{\rho}_i^f$ being the reduced density matrix obtained at the end of the LZ quench ($t=t_f$). Since $S_1 = S_2$, we finally have $E = S_1^f (S_1^f + 2 S_3^f)$. 

Far away from the avoided crossing, the final state can be written as $\ket{\psi (t_f)} = c_1 \ket{eeg} + c_2 \ket{\psi_+ e}$. Defining the density matrix of the total system as $\hat \rho(t_f)=|\psi(t_f)\rangle\langle\psi(t_f)|$ and tracing over the third qubit yields, 
\begin{align}
    \rho_{12}^f &= |c_1|^2 |ee\rangle\langle ee| + |c_2|^2 |\psi_+\rangle\langle\psi_+|,
\end{align}
and tracing over the second and third qubits gives us, 
\begin{align}
    \rho_1^f &= \left( |c_1|^2 + \dfrac{|c_2|^2}{2} \right)|e\rangle\langle e| + \dfrac{|c_2|^2}{2} |g\rangle\langle g|.
\end{align}
Since the reduced density matrices depend only on the populations and not on the relative phase between $\ket{eeg}$ and $\ket{\psi_+ e}$, we can use Eq.~(\ref{eq:P_MLZT_eeg_psi+e}), i.e., by taking $|c_2|^2=P_+$. The latter also implies that $t_f=\infty$. Finally, we obtain 
\begin{align}
    S_3^f &=  - P_+ \log_2 P_+ - (1-P_+) \log_2 (1-P_+) \\
    S_1^f &= - \dfrac{P_+}{2} \log_2 \left( \dfrac{P_+}{2} \right) - \left(1 - \dfrac{P_+}{2} \right) \log_2 \left( 1 - \dfrac{P_+}{2} \right).
\end{align}
It is straightforward to verify that $S_1$ attains its maximum when $P_+=1$, i.e., when there is a complete transfer of population from $\ket{eeg}$ to $\ket{\psi_+ e}$. On the other hand, $S_3$ peaks at $P_+=1/2$, i.e. when the populations in $\ket{\psi_+ e}$ and $\ket{eeg}$ are equal, as expected. $E = 0$ for a completely unentangled state and attains its maximum value $\sim 2.53$ when $S_1^f = S_2^f = S_3^f$ (for any superposition of these two states), i.e. for a tripartite entangled state which is LU equivalent to the $W$ state, $\ket{W} = (1/\sqrt{3}) (\ket{gee} + \ket{ege} + \ket{eeg})$. For the latter to happen, we require $P_+=2/3$, which provides the entanglement entropy, $S_i^f=\log_2 3 - (2/3)$ $\forall i$. 

\section{Details on GHZ state preparation in the triangular setup} \label{sec:SM_GHZ}
For creating the LU equivalent of the GHZ state, $\ket{\phi} = (1/\sqrt{2}) (\ket{ggg} + e^{i\phi}\ket{eee})$, starting from $\ket{ggg}$, where $\phi$ is a dynamical phase obtained during the quench process, first, we use the $\ket{ggg} - \ket{\psi_+ e}$ second-order avoided crossing. The position of the mobile atom is quenched in a way that the LZ transition leads to equal populations in both the states. Using Eq.~(\ref{equation:P_MLZT}), we get the transition probability as,
\begin{equation}
    P_{\ket{ggg} \rightarrow \ket{\psi_+ e}} = 1 - \exp \left( - \dfrac{4 \pi \Omega^4 D \left( V_0/2\Delta \right)^{1/3}}{3 v \Delta^3 \sqrt{\left(V_0/2\Delta \right)^{1/3} - 1/4}} \right),
\end{equation}
and from that we can obtain the quench rate $v$ required to obtain equal populations in $\ket{ggg}$ and $\ket{\psi_+ e}$ as,
\begin{equation}
    v = \dfrac{4 \pi \Omega^4 D \left( V_0/2\Delta\right)^{1/3}}{3 (\ln{2}) \Delta^3 \sqrt{\left( V_0/2\Delta\right)^{1/3} - 1/4}}.
\end{equation}
After the first LZ transition, we turn off the Rabi coupling and move the third atom to the vicinity of the $\ket{\psi_+ e} - \ket{eee}$ avoided crossing, which is first-order in nature and demands a relatively weaker Rabi coupling strength compared to the previous transition. The transition probability across the $\ket{\psi_+ e}-\ket{eee}$ avoided crossing is obtained as,
\begin{equation}
    P_{\ket{\psi_+ e} \rightarrow \ket{eee}} = 1 - \text{exp} \left( - \dfrac{2\pi \Omega^2 D \bar V_0^{1/3}}{3 v^\prime (\Delta - V_0) \sqrt{\bar V_0^{1/3} - 1/4}} \right),
\end{equation}
where $\bar V_0=V_0/(\Delta - V_0)$  and $v^\prime$ is the sweep rate across the $\ket{\psi_+}-\ket{eee}$ avoided crossing. At the end, we obtain the populations as, $P_{\ket{ggg}} = 1 - P_{\ket{ggg} \rightarrow \ket{\psi_+ e}}$, $P_{\ket{\psi_+ e}} = P_{\ket{ggg} \rightarrow \ket{\psi_+ e}} (1 - P_{\ket{\psi_+ e} \rightarrow \ket{eee}})$ and $P_{\ket{eee}} = P_{\ket{ggg} \rightarrow \ket{\psi_+ e}} P_{\ket{\psi_+ e} \rightarrow \ket{eee}}$. Taking parameters such that, $P_{\ket{ggg} \rightarrow \ket{\psi_+ e}}\sim 0.5$ and $P_{\ket{\psi_+ e} \rightarrow \ket{eee}}\sim 1$, we create the desired GHZ state.

\section{Pyramid: Preparation of Doubly-Excited Cyclic States}
\label{sec:CycStatn}

Here, we discuss the details concerning the preparation of a more general two-excitation cyclic state, 
\begin{equation}
    \ket{\psi_{2+} (n)} = \left( \dfrac{1}{\sqrt{M_n}} \sum\limits_{i=1}^{N_b} \ket{i, i+n} \right)\otimes|e\rangle, 
\end{equation}
where the two excitations are separated by $n-1$ ground state atoms at the base of the pyramid, and $\ket{i,i+n} = \ket{g^1 \hdots g^{i-1} e^i g^{i+1} \hdots e^{i+n} \hdots g^{N_b}}$, with $i \equiv i+N_b$ and $n\leq N_b/2$. $M_n$ is a normalization constant, which is $N_b$ for $n<N_b/2$ and $2N_b$ for $n=N_b/2$ in the case of even $N_b$. As we have considered in the main text, the atoms in the base experience a detuning $\Delta$ and Rabi frequency, $\Omega$, whereas for the mobile atom, we take $\Omega = \Delta = 0$. In this scenario, the effect of the mobile atom can be taken into account through an effective detuning for the atoms in the base, and we arrive at the Hamiltonian [Eq.~(\ref{hbpyr}) in the main text],
\begin{equation}
\hat{H}_{\text{B}} = - \Delta_{\rm{eff}}(t) \sum\limits_{i=1}^{N_b} \hat{\sigma}_{ee}^i + \Omega \sum\limits_{i=1}^{N_b} \hat{\sigma}_x^i + \sum\limits_{i<j}^{N_b} V_{ij} \hat{\sigma}_{ee}^i \hat{\sigma}_{ee}^j.
\end{equation}
When $\Omega=0$, the energy of $\ket{Ge}$ is zero and that of $\ket{\psi_{2+}(n)}$ is $$E_{\psi_{2+} (n)}^{(0)} = - 2\Delta +\frac{C_6}{r_n^6} + \frac{2C_6}{D^6\left[(x/D)^2 + 1/(4\sin^2(\pi/N_b))\right]^3},$$ where $r_n=D \sin (n\pi/N_b)/\sin(\pi/N_b)$. These two states exhibit a crossing at $\Delta_{\rm{eff}}^n = C_6/2r_n^6$ or equivalently at
\begin{equation}
    x_c (n) =D \left[\left( \dfrac{2V_0}{2\Delta - \dfrac{C_6}{r_n^6}} \right)^{1/3} - \dfrac{1}{4 \sin^2 (\pi/N_b)}\right]^{1/2}, \label{equation:x_c_n}
\end{equation} 
as long as the detuning $\Delta$ is sufficiently larger than $C_6/2r_n^6$, while keeping it sufficiently smaller than $C_6/2r_n^6 + 64 V_0 \sin^6 (\pi/N_b)$.
When $\Omega\neq 0$, the $\ket{Ge} -\ket{\psi_{2+} (n)}$ level crossing transforms into a second-order avoided crossing, mediated by $\ket{We}$, where $\ket{W} = (1/\sqrt{N_b}) \sum\limits_{i=1}^{N_b} \ket{g^1 \hdots g^{i-1} e^i g^{i+1} \hdots g^{N_b}}$, with energy $E_{We}^{(0)} = -C_6/2r_n^6$ at $x_c(n)$ when $\Omega = 0$. An effective Hamiltonian (up to second order in $\Omega$) describing the LZ transition between the states can be constructed using Eq.~(\ref{equation:DPT_Heff}). It also incorporates corrections arising from the triply-excited states of the base atoms, in which there is at least one pair of excited atoms that are $n$ sites apart. Denoting those states as $\ket{\psi_{3+}(n,m)} \propto \sum\limits_{i=1}^{N_b} \ket{i,i+n,i+m}$, their energy at $x_c(n)$ is given by $E_{\psi_{3+}(n,m)} = (C_6/r_m^6) + (C_6/r_{|n-m|}^6) - (C_6/2r_{n}^6)$. 

When the effective coupling $\sim \sqrt{N_b} \Omega$ is much smaller than the transition energies to these intermediate states, we obtain an effective Hamiltonian in the vicinity of $x=x_c(n)$ as,
\begin{widetext}
\begin{equation}\label{eq:eff_Ham_Ge_2exc_gen}
        \hat{H}_{\text{eff}}^{(2)} = \begin{pmatrix}
            \dfrac{N_b \Omega^2}{C_6/2r_n^6} & \dfrac{2(N_b/\sqrt{M_n}) \Omega^2}{C_6/2r_n^6} \\
            \dfrac{2(N_b/\sqrt{M_n}) \Omega^2}{C_6/2r_n^6} & - 2\Delta + \dfrac{C_6}{r_n^6} + \dfrac{2V_0}{[(x/D)^2 + 1/4\sin^2(\pi/N_b)]^3} + \dfrac{4(N_b/M_n) \Omega^2}{C_6/2r_n^6} + \Sigma^{(3)}_n 
        \end{pmatrix}
    \end{equation}
\end{widetext}
The dependence on $n$ in $x_c (n)$ is suppressed for brevity, and $\Sigma^{(3)}_n$ corresponds to the energy shifts to $\ket{\psi_{2+} (n)}$ from all the triply-excited states and is given by
\begin{align}
    \Sigma^{(3)}_{n < N_b/2} &= - \dfrac{4\Omega^2}{C_6(1/r_{2n}^6 + 1/2r_n^6)} \nonumber \\
&\hspace{0.5cm} -\sum\limits_{\substack{m = 1 \\ m \neq n \\ m\neq 2n, N_b-n}}^{N_b-1} \dfrac{\Omega^2}{C_6(1/r_m^6 + 1/r_{|n-m|}^6 - 1/2r_n^6)} \label{eq:triple-contrib-small_n}
\end{align}
and 
\begin{align}
    \Sigma^{(3)}_{N_b/2} &= - \sum\limits_{m=1}^{(N_b/2)-1} \dfrac{2\Omega^2}{C_6(1/r_m^6 + 1/r_{(N_b/2)-m}^6 - 1/2r_{N_b/2}^6)}
\end{align}
Note that Eq.~(\ref{eq:triple-contrib-small_n}) is not valid for $n = N_b/3$, in which case the numerator in the first term is modified to $3\Omega^2$. Finally, using Eq.~(\ref{equation:P_MLZT}) we obtain the transition probability to the state $\ket{\psi_{2+}(n)}$ for a sweep rate $v$ as, $P_{n+}= 1 - e^{-2\pi \Gamma_n}$, where 
\begin{equation}\label{eq:P_Ge_2exc_gen}
    \Gamma_n = \dfrac{2 (N_b^2/M_n) \Omega^4 D^2 (2V_0)^{1/3}}{3 v x_c (n) (C_6/2r_n^6)^2[2\Delta - (C_6/r_n^6)]^{4/3}}.
\end{equation}
In the main text, we discuss the preparation of a cyclic state with $N_b=8$ and $n=1$ (nearest-neighbor excitations on the base). The final population we obtained using the exact numerical calculations is in excellent agreement with the transition probability obtained using the effective Hamiltonian.

\begin{widetext}
\begin{center}
\begin{table}
\begin{tabular}{|p{1cm} |p{5cm}|p{6cm}|p{5cm}|}
\hline
S. No. & Transition & $\Delta_l$ & Min. $N_b$ for No Overlap \\
\hline
1. & $\ket{Ge}-\ket{We}$ & 0 & $N_b \geq 7$ \\
\hline
2. & $\ket{Ge}-\ket{\psi_{2+}(n^\prime)}\ket{e}$ & $C_6/2r_{n^\prime}^6$ & $N_b \geq 7$ \\
\hline
3. & $\ket{\psi_{2+}(1)}\ket{e} - \ket{\psi_{3+}(1,m)}\ket{e}$ & $C_6/r_m^6 + C_6/r_{m-1}^6$ & $N_b \geq 7$ \\
\hline
4. & $\ket{\psi_{2+}(1)}\ket{e} - \ket{\psi_{4+}(1,m_1,m_2)}\ket{e}$ & $C_6/2r_{m_1}^6 + C_6/2r_{m_2}^6 + C_6/2r_{m_1-1}^6 + C_6/2r_{m_2 - 1}^6 + C_6/2r_{m_2-m_1}^6$ & Does not exist \\
\hline
\end{tabular}
\caption{The lower bound, $\Delta_l$ of $\Delta$, for the existence of various first- and second-order crossings that may hinder the preparation of $\ket{\psi_{2+} (1)}$. $\ket{\psi_{3+} (n,m)}$ and $\ket{\psi_{4+} (1, m_1, m_2)}$ correspond to symmetric superpositions of triply-excited and quadruply-excited states respectively, where at least a pair of nearest-neighbor atoms occupy the Rydberg state.}
\label{table:Delta_R_intervals}
\end{table}
\end{center}
\end{widetext}

Taking into account the range of $\Delta_{\rm{eff}}$ that can be varied using the mobile atom, we may further restrict the value of $\Delta$ such that other avoided crossings (first- and second-order) that might impact the preparation of a given cyclic state $\ket{\psi_{2+} (n)}$ can be eliminated. Each of the additional avoided crossings involving the states $\ket{Ge}$ and $\ket{\psi_{2+} (n)}$ (provided in Table~\ref{table:Delta_R_intervals} for $n=1$) exists only for $\Delta_l < \Delta < \Delta_l + \delta$, where $\delta = 64 V_0 \sin^6 (\pi/N_b)$ is the width of this interval and shrinks with increasing $N_b$. As a result, for $n=1$ and $N_b>6$, the avoided crossings provided in Table~\ref{table:Delta_R_intervals} do not impose any restrictions on  $\Delta$, since its lower bound $\Delta_l$ lies either well below or well above $V_0/2$, except for some of the quadruply-excited states. In the latter case too, we find that it is always possible to find a suitable $\Delta$ that eliminates these avoided crossings. The value of $\Delta$ used to prepare the cyclic states in Fig.~\ref{fig:4} of the main text ensures this. 

\bibliography{references.bib}
\end{document}